\documentclass[journal]{IEEEtran}
\usepackage{amsmath,amssymb,amsfonts}
\usepackage{array}
\usepackage[caption=false,font=footnotesize,labelfont=sf,textfont=sf]{subfig}
\usepackage{textcomp}
\usepackage{stfloats}
\usepackage{url}
\usepackage{graphicx}
\usepackage{xcolor}
\usepackage{cite}
\usepackage{acronym}
\usepackage{orcidlink}
\hypersetup{hidelinks}
\newcommand{\orcidA}{\orcidlink{0009-0002-0487-0508}}
\newcommand{\orcidB}{\orcidlink{0000-0002-9730-2472}}
\newcommand{\orcidC}{\orcidlink{0000-0001-5731-5351}}
\newcommand{\orcidD}{\orcidlink{0000-0002-2167-7286}}
\newcommand{\orcidE}{\orcidlink{0000-0002-1996-7292}}

\begin{document}
% Num  -----------  
\acrodef{5G}{Fifth Generation}
\acrodef{6G}{Sixth Generation}
% A -----------  
\acrodef{AI}{Artificial Intelligence}
\acrodef{ABC}{Artificial Bee Colony}
\acrodef{ACE}{Active Constellation Extension}
\acrodef{AGA}{Adaptive Genetic Algorithm}
\acrodef{ACLR}{Adjacent Channel Leakage Ratio}
\acrodef{ANATEL}{National Telecommunications Agency}
\acrodef{NN}{Neural Network}
\acrodef{AWGN}{Additive White Gaussian Noise}
\acrodef{API}{Application Programming Interface}
% B -----------  
\acrodef{BBO}{Biogeography-Based Optimization}
\acrodef{BER}{Bit Error Rate}
\acrodef{BPTS}{Bilayer Partial Transmit Sequence}
% C -----------  
\acrodef{CCNF}{Constrained Clipping Noise Filtering}
\acrodef{CUPSO}{Continuous-Unconstrained Particle Swarm Optimization}
\acrodef{CP}{Cyclic Prefix}
\acrodef{CSS}{Cyclic Shift Sequence}
\acrodef{CDF}{Cumulative Distribution Function}
\acrodef{CCDF}{Complementary Cumulative Distribution Function}
% D ----------- 

\acrodef{DL}{Deep Learning}
\acrodef{DQL}{Deep Q-Learning}
\acrodef{DQN}{Deep Q-Network}
\acrodef{DNN}{Deep Neural Network}
\acrodef{DDPG}{Deep Deterministic Policy Gradient}
\acrodef{DFT}{Discrete Fourier Transform}
\acrodef{DFT-s-GFDM}{Discrete Fourier Transform Spread Generalized
Frequency Division Multiplexing}
\acrodef{DSI}{Dummy Sequence Insertion}
\acrodef{DUN}{Deep Unfolding Network}
% E -----------  
\acrodef{EGA}{Elitist Genetic Algorithm}
\acrodef{ENC}{Enhanced Nonlinear Companding}
% F -----------  
\acrodef{FBMC}{Filter Bank Multicarrier}
\acrodef{FPGA}{Field-Programmable Gate Array}
\acrodef{FFT}{Fast Fourier Transform}
\acrodef{FSC}{Frequency Selective Channels}
\acrodef{FCSM}{Fully Connected Supervised Method}
%G -----------  
\acrodef{GA}{Genetic Algorithms}
\acrodef{GFDM}{Generalized Frequency Division Multiplexing}
%H -----------  
\acrodef{GPU}{Graphics Processing Unit}
\acrodef{HGA}{Hybrid Genetic Algorithms}
%I -----------  
\acrodef{ICF}{Iterative Clipping and Filtering Intercarrier Interference}
\acrodef{ICI}{Intercarrier Interference}
\acrodef{IDFT}{Inverse Discrete Fourier Transform}
\acrodef{IFFT}{Inverse Fast Fourier Transform}
\acrodef{ISI}{Intersymbolic Interference}
\acrodef{ISI}{Intersymbol Interference}
\acrodef{ISM}{Industrial, Scientific and Medical}
%L -----------  
\acrodef{LTE}{Long-Term Evolution}
%M_________
\acrodef{MCSA}{Memory-less Continuous Search Algorithm}
\acrodef{MDP}{Markov Decision Processes}
\acrodef{MLP}{Multilayer Perceptron}
\acrodef{MSE}{Mean Square Error}
\acrodef{ML}{Machine Learning}
\acrodef{MIMO}{Multiple-Input Multiple-Output}

%N -----------  
\acrodef{NOMA}{Non-Orthogonal Multiple Access}
\acrodef{NR}{New Radio}
%O -----------  
\acrodef{OFDM}{Orthogonal Frequency Division Multiplexing}
\acrodef{OQAM}{Offset Quadrature Amplitude Modulation}
\acrodef{OOBE}{Out-of-Band Emissions}
%P -----------  
\acrodef{PAPTR}{Peak Average Power and Time Reduction} 
\acrodef{PAPR}{Peak-to-Average Power Ratio}
\acrodef{PA}{Power Amplifier}
\acrodef{PHY}{Physical Layer}
\acrodef{PLSA}{Pattern-Learning Search Algorithm}
\acrodef{PMF}{Probability Mass Function}
\acrodef{PTS}{Partial Transmit Sequence}
\acrodef{PSO}{Particle Swarm Optimization}
\acrodef{PSD}{Power Spectral Density}
\acrodef{PSK}{Phase Shift Keying}
\acrodef{PPO}{Proximal Policy Optimization}
\acrodef{PRT}{Peak Reduction Tone Radio}
\acrodef{PRnet}{PAPR-Reducing Network}

%Q -----------  

\acrodef{QAM}{Quadrature Amplitude Modulation}

%R -----------  
\acrodef{RAN}{Radio Access Network}
\acrodef{ReLU}{Rectified Linear Unit}
\acrodef{RF}{Radiofrequency}
\acrodef{RMS}{Root Mean Square}
\acrodef{RL}{Reinforcement Learning}

%S -----------  
\acrodef{SLM}{Selected Mapping}
\acrodef{SAC}{Soft Actor-Critic}
\acrodef{SGD}{Stochastic Gradient Descent}
\acrodef{SNR}{Signal-to-Noise Ratio}

%T -----------  
\acrodef{TD3}{Twin Delayed Deep Deterministic Policy Gradient}
\acrodef{TD}{Temporal-Difference}
\acrodef{TI}{Tone Injection}
\acrodef{TR}{Tone Reservation}
\acrodef{TT-RDNN}{Tensor-train Residual Deep Neural Network}
\acrodef{TVWS}{TV White Space}

%U -----------  
\acrodef{UHF}{Ultra High Frequency}
\acrodef{U}{Unlicensed}
%V -----------  
\acrodef{VHF}{Very High Frequency}

%Z -----------  
\acrodef{ZF}{Zero Forcing}

%W -----------  
%\acrodef{WLAN}{Wireless Local-Area Network}

\title{Reinforcement Learning Based Pilot Mapping for PAPR Mitigation in OFDM}

\author{Bianca S. de C. da Silva\orcidA{}, Anderson R. R. Marins\orcidB{}, Luiz A. M. Pereira\orcidC{}, Felipe A. P. de Figueiredo\orcidD{}, and Luciano L. Mendes\orcidE{},~\IEEEmembership{Member,~IEEE}%
\thanks{This work has been submitted to the IEEE for possible publication. Copyright may be transferred without notice, after which this version may no longer be accessible.}%
\thanks{This work was supported by the following research projects and funding agencies: the Brasil 6G Project, supported by RNP/MCTI under Grant 01245.010604/2020-14; the xGMobile Project – EMBRAPII Inatel Competence Center for 5G and 6G Networks, code XGM-AFCCT-2026-7-10-2, funded by EMBRAPII/MCTI under Grant 052/2023 PPI IoT/Manufacturing 4.0 and by FAPEMIG under Grants PPE-00124-23, APQ-04523-23, APQ-05305-23, APQ-01558-24, APQ-03162-24, APQ-02782-25, BIS-00529-25, and RED-00194-23; CNPq under Grants 443974/2024-1, 440288/2024-0, and 405014/2025-2; the SEMEAR Project, supported by FAPESP under Grant 22/09319-9; the SAMURAI Project, supported by FAPESP under Grant 20/05127-2; and the 5G and 6G Networks Competence Center, supported by Finep under Reference No. 1060/2, Contract No. 0-1-25-0883-00. We also acknowledge the support of ABRINT, MODIRUM | GESPI, NIC.br, Ericsson Brasil, and Volkswagen Truck \& Bus.}%
\thanks{The authors are with the National Institute of Telecommunications (INATEL), Santa Rita do Sapuca\'{i}, MG, Brazil (e-mail: bianca.sabrina@dtel.inatel.br).}}

\markboth{Preprint submitted to IEEE Wireless Communications Letters}%
{da Silva \MakeLowercase{\textit{et al.}}: Reinforcement Learning Based Pilot Mapping for PAPR Mitigation in OFDM}

\maketitle

\begin{abstract}
This letter proposes a \ac{DQN} that maps reserved OFDM subcarriers to data-constellation points to reduce the \ac{PAPR}. Each decision updates a single subcarrier, so the action space grows linearly with the number of reserved tones, and a shared Q-network with only 13{,}378 parameters evaluates all 801 actions. With 1024 subcarriers and 50 reserved tones, the \ac{DQN} reduces the PAPR by 2.50~dB at a \ac{CCDF} of $10^{-3}$, 0.4~dB more than \ac{TR}, while a hybrid \ac{TR}+\ac{DQN} reaches 2.83~dB, matching partial transmit sequence without side information.
\end{abstract}


%=====================================================================
\section{Introduction}
%=====================================================================
\IEEEPARstart{T}{he} high \ac{PAPR} of \ac{OFDM} forces the \ac{PA} to operate with a large back-off, which reduces its efficiency and, in peak-power-limited scenarios, the coverage of the link. This limitation is critical in \ac{TVWS} systems, where Brazilian regulation restricts the peak power delivered to the antenna to $1$~W~\cite{Anatel_TVWS_2021,5gRange_2024}, but it equally affects \ac{NR}, unlicensed-band, and satellite transmitters~\cite{Wang_Tellambura_2005,rahmatallah2013peak}. Classical techniques, such as clipping and filtering, \ac{SLM}, and \ac{PTS}, either distort the signal or require side information and a search over candidate signals~\cite{Li_Cimini_1998,rahmatallah2013peak}.

Among the distortionless techniques, \ac{TR} reserves a small set of subcarriers to generate a peak-canceling signal, requires no side information, and leaves the receiver unchanged~\cite{tellado2000peak,1261335}. It remains an active topic, with recent works on its error vector magnitude~\cite{elhassan2020evm}, its joint design with the \ac{PA} nonlinearity~\cite{kryszkiewicz2018amplifier}, and its combination with index modulation~\cite{nguyen2026tone}. However, the reserved tones are optimized by iterative algorithms designed for continuous values, whose performance degrades when the tones are restricted to a discrete set.

Learning-based approaches have also been proposed, including autoencoders~\cite{8240644}, deep unfolding of clipping algorithms~\cite{nguyen2022deep}, mask-based reduction~\cite{he2026mask}, \acp{NN} that approximate the \ac{TR} signal~\cite{wang2020tone,li2021extreme}, supervised \acp{NN} trained with search-generated data~\cite{10639125}, and deep \ac{RL} combined with \ac{TR}~\cite{kumar2026drl}. Most of them rely on large datasets produced by a reference algorithm, modify the constellation or the receiver, or are evaluated in small systems, since the number of tone configurations grows exponentially with the number of reserved subcarriers.

This letter proposes a \ac{DQN} that learns to set the values of reserved subcarriers, drawn from the data $\mathcal{M}$-\ac{QAM} constellation, without training datasets or search procedures. The main contributions are:
\begin{enumerate}
\item A factorized \ac{RL} formulation in which each decision assigns a constellation point to a single reserved subcarrier, so the action space grows linearly with the number of pilots, the signal is updated without additional \acp{IFFT}, and the latency per symbol is fixed.
\item A compact state that describes each action by its estimated effect on the largest peaks, combined with a shared Q-network whose size does not depend on the number of pilots and whose evaluation can be pruned to the most promising actions without retraining.
\item A hybrid \ac{TR}+\ac{DQN} scheme in which the same policy refines the \ac{TR} solution without additional training.
\item An evaluation against \ac{TR} and \ac{PTS} with $1024$ subcarriers, including \ac{PA} efficiency and peak-power-limited \ac{BER} per information bit.
\end{enumerate}

%=====================================================================
\section{System Model and Tone Reservation}\label{sec:model}
%=====================================================================
Consider an \ac{OFDM} symbol with $K$ subcarriers, in which a fixed set $\mathcal{R}$ of $K_\text{p}$ subcarriers is reserved for \ac{PAPR} reduction and the remaining $K-K_\text{p}$ carry $\mathcal{M}$-\ac{QAM} data. The frequency-domain symbol is $\mathbf{s}+\mathbf{c}$, where $\mathbf{s}$ is zero on $\mathcal{R}$ and $\mathbf{c}$ is nonzero only on $\mathcal{R}$. The oversampled time-domain signal, with oversampling factor $f_a$, is
\begin{equation}
\mathbf{x}(\mathbf{c}) = \mathbf{F}^{H}_{Kf_a}\left(\mathbf{s}+\mathbf{c}\right) = \mathbf{x}_\text{d} + \mathbf{W}_\mathcal{R}\,\mathbf{c}_\mathcal{R},
\label{eq:TR_signal}
\end{equation}
where $\mathbf{F}_{Kf_a}$ is the normalized Fourier matrix, $\mathbf{x}_\text{d}$ is the data signal, $\mathbf{c}_\mathcal{R}\in\mathbb{C}^{K_\text{p}}$ collects the reserved values, and the columns $\mathbf{w}_k$ of $\mathbf{W}_\mathcal{R}$ are the time-domain waveforms of the reserved subcarriers. The \ac{PAPR} is
\begin{equation}
\mathcal{P} = \frac{\max_n |x_n|^{2}}{\mathbb{E}\left[|x_n|^{2}\right]}.
\label{eq:papr}
\end{equation}
After a \ac{CP} is inserted, the signal is amplified by a memory-polynomial \ac{PA} and transmitted over a flat Rayleigh block-fading channel $h\sim\mathcal{CN}(0,1)$. The receiver removes the \ac{CP}, applies the \ac{FFT}, performs zero-forcing equalization, and discards the reserved subcarriers; hence, no side information is required. Channel estimation is assumed to rely on dedicated reference signals.

\textit{Tone reservation:} the values $\mathbf{c}_\mathcal{R}$ are chosen to minimize $\max_n|x_n(\mathbf{c})|$ over an admissible set $\mathcal{C}$. A low-complexity solution is the clipping-noise projection algorithm~\cite{tellado2000peak,6016227}: at iteration $i$, the clipping noise $e_n^{(i)}=(|x_n^{(i)}|-A)e^{j\arg(x_n^{(i)})}$ of the samples above the threshold $A=\beta\sqrt{\mathbb{E}[|x_{\text{d},n}|^2]}$ is projected onto the reserved subcarriers,
\begin{equation}
\mathbf{c}_\mathcal{R}^{(i+1)} = \Pi_{\mathcal{C}}\!\left(\mathbf{c}_\mathcal{R}^{(i)} - \eta\,\mathbf{W}_\mathcal{R}^{H}\,\mathbf{e}^{(i)}\right),
\label{eq:TR_update}
\end{equation}
where $\eta$ is the step size and $\Pi_{\mathcal{C}}(\cdot)$ is the projection onto $\mathcal{C}$. Each iteration requires one \ac{FFT} and one \ac{IFFT} of size $Kf_a$. For a fair comparison, $\mathcal{C}$ is the data constellation $\mathcal{Q}$: the update is performed on a continuous variable, and each iterate is quantized to $\mathcal{Q}$ before its \ac{PAPR} is evaluated; the iterate with the lowest \ac{PAPR} is transmitted.

%=====================================================================
\section{Proposed DQN-Based Pilot Mapping}\label{sec:prop}
\begin{figure}[!t]
\centering
\includegraphics[width=\columnwidth]{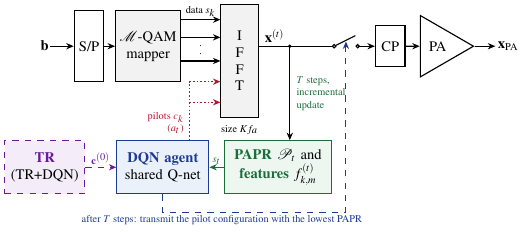}
\caption{\ac{DQN}-based \ac{OFDM} transmitter. The \ac{DQN} sets the reserved subcarriers over $T$ decision steps; in \ac{TR}+\ac{DQN}, the initial pilots are given by \ac{TR}. The configuration with the lowest \ac{PAPR} is transmitted.}
\label{fig:tx}
\end{figure}

%=====================================================================
Selecting all $K_\text{p}$ values jointly would require $\mathcal{M}^{K_\text{p}}$ actions (e.g., $16^{50}$), which is intractable. Instead, each \ac{OFDM} symbol defines an episode with a fixed number $T$ of decision steps, and each step modifies a single pilot, as shown in Fig.~\ref{fig:tx}. The pilots are initialized with random points of $\mathcal{Q}$, and, after the $T$ steps, the configuration with the lowest \ac{PAPR} visited during the episode is transmitted. Hence, the latency per symbol is fixed.

\textit{Action space:} the action $a_t\in\{0,\ldots,\mathcal{M}K_\text{p}\}$ assigns, for $a_t<\mathcal{M}K_\text{p}$, the point $q_m\in\mathcal{Q}$, $m=a_t \bmod \mathcal{M}$, to the pilot $k=\lfloor a_t/\mathcal{M}\rfloor$, whereas $a_t=\mathcal{M}K_\text{p}$ keeps all pilots unchanged. The action space has $\mathcal{M}K_\text{p}+1$ elements, which grows linearly with $K_\text{p}$. Since a single pilot changes, the signal is updated without an \ac{IFFT}, with $\mathcal{O}(Kf_a)$ operations,
\begin{equation}
\mathbf{x}^{(t)} = \mathbf{x}^{(t-1)} + \big(q_m - c_k^{(t-1)}\big)\mathbf{w}_k.
\label{eq:incremental}
\end{equation}

\textit{State:} rather than feeding raw samples, the state provides one feature per action, given by the estimated \ac{PAPR} variation if pilot $k$ receives $q_m$,
\begin{equation}
f_{k,m}^{(t)} = 10\log_{10}\!\frac{\max_{n\in\mathcal{N}_t}\big|x_n^{(t)} + (q_m - c_k^{(t)}) w_{k,n}\big|^{2}}{\bar{P}_{k,m}^{(t)}} - \mathcal{P}_t,
\label{eq:features}
\end{equation}
where $\mathcal{N}_t$ contains the positions of the $K_\text{pk}$ largest local peaks of $|\mathbf{x}^{(t)}|$, $\bar{P}_{k,m}^{(t)}$ is the exact average power after the update, and $\mathcal{P}_t$ is the current \ac{PAPR} in dB. Restricting the peak search to $\mathcal{N}_t$ reduces the cost of each feature from $\mathcal{O}(Kf_a)$ to $\mathcal{O}(K_\text{pk})$. The state is completed by the normalized magnitudes of the $K_\text{pk}$ peaks, $\mathcal{P}_t$, and the step index.

\textit{Reward:} the reward is $r_t = \kappa(\mathcal{P}_{t-1} - \mathcal{P}_t)$, with $\kappa>0$. Since the rewards telescope, the undiscounted return $\kappa(\mathcal{P}_0-\mathcal{P}_T)$ is the total \ac{PAPR} reduction of the symbol. The policy is trained with the standard \ac{DQN}~\cite{mnih2015human,stablebaselines3_dqn}, i.e., experience replay, a target network, and $\epsilon$-greedy exploration, with a new random symbol in every episode.

\textit{Shared Q-network:} a conventional \ac{MLP} with one output per action must learn which output corresponds to each feature, and its size grows with $\mathcal{M}K_\text{p}$. However, the value of an action depends on its own feature and on the global condition of the symbol, but not on the index of the pilot. Therefore, all update actions are evaluated by the same network,
\begin{equation}
Q\big(s_t,(k,m)\big) = \phi\big(\mathbf{w}_f\, f_{k,m}^{(t)} + \mathbf{W}_g\,\mathbf{g}(s_t) + \mathbf{b}_g\big),
\label{eq:shared_q}
\end{equation}
where $\mathbf{g}(s_t)\in\mathbb{R}^{h}$ is produced by a two-layer \ac{MLP} from the global part of the state, $\mathbf{w}_f$, $\mathbf{W}_g$, and $\mathbf{b}_g$ are trainable, and $\phi(\cdot)$ is a two-layer \ac{MLP} with \ac{ReLU} activations and a scalar output. The Q-value of the action that keeps the pilots unchanged is a linear function of $\mathbf{g}(s_t)$. The network is equivariant to permutations of pilots and constellation points, every transition trains the rule used by all actions, and, with $h=64$, it has only $13{,}378$ parameters for $801$ actions, regardless of $\mathcal{M}K_\text{p}$.

\textit{Action pruning:} since~\eqref{eq:features} already estimates the effect of each action, the network can be evaluated only on the $L$ actions with the largest estimated reduction, plus the action that keeps the pilots, without any retraining.

\textit{Hybrid TR+DQN:} because the state depends only on the current signal, the policy can refine any initial configuration. In \ac{TR}+\ac{DQN}, \ac{TR} runs for $I$ iterations and the \ac{DQN} episode starts from its quantized solution. Since the best visited configuration is transmitted, the \ac{PAPR} of \ac{TR}+\ac{DQN} never exceeds that of \ac{TR}, and no additional training is needed.

\textit{Complexity:} the \ac{DQN} requires one initial \ac{IFFT} and, per step, $\mathcal{O}(\mathcal{M}K_\text{p}K_\text{pk})$ operations for the features, $\mathcal{O}(\mathcal{M}K_\text{p}h^2)$ for the Q-network (or $\mathcal{O}(Lh^2)$ with pruning), and $\mathcal{O}(Kf_a)$ for~\eqref{eq:incremental}, without any \ac{FFT} during the $T$ steps. \ac{TR} costs $\mathcal{O}(IKf_a\log_2(Kf_a))$, whereas \ac{PTS} costs $\mathcal{O}(DKf_a\log_2(Kf_a)+u^{D-1}DKf_a)$, which grows exponentially with the number $D$ of sub-blocks.

%=====================================================================
\section{Numerical Results}\label{sec:results}
%=====================================================================
We consider $K=1024$, $16$-\ac{QAM} for data and pilots, $K_\text{p}=50$ ($4.9\%$) uniformly spaced reserved subcarriers at positions $8+20i$, $i=0,\ldots,49$, and $f_a=4$. The \ac{DQN} uses $T=16$, $K_\text{pk}=8$, $\kappa=10$, $h=64$, Adam with learning rate $10^{-4}$, $\gamma=0.9$, a replay buffer of $200{,}000$ transitions, mini-batches of $256$, target updates every $2{,}000$ steps, and $\epsilon$ decaying from $1$ to $0.02$ over $30\%$ of the $500{,}000$ training steps ($31{,}250$ symbols). \ac{TR} runs $I=16$ iterations, starts from the same random pilots as the \ac{DQN}, and has $\beta$ and $\eta$ tuned on $500$ validation symbols. \ac{PTS} uses $D=4$ contiguous sub-blocks and $u=4$ phases, i.e., $64$ candidates and $6$ bits of side information per symbol, assumed error-free. All methods are evaluated on $10{,}000$ unseen symbols, and \ac{DQN} and \ac{TR}+\ac{DQN} share the same trained policy. The \ac{BER} is given as a function of the energy per information bit, $E_b=E_\text{tx}/N_\text{b}$, where $E_\text{tx}$ includes the pilot energy and $N_\text{b}$ is $(K-K_\text{p})\log_2\mathcal{M}$ for the methods with reserved subcarriers, $K\log_2\mathcal{M}$ for conventional \ac{OFDM}, and $K\log_2\mathcal{M}-(D-1)\log_2 u$ for \ac{PTS}, i.e., $3.805$, $4$, and $3.994$~b/s/Hz, respectively.

\begin{figure}[!t]
\centering
\includegraphics[width=0.88\columnwidth]{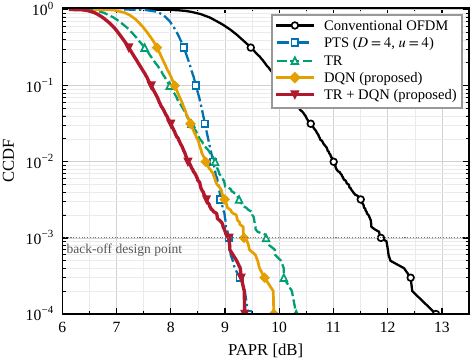}
\caption{\ac{CCDF} of the \ac{PAPR} ($K=1024$, $16$-\ac{QAM}, $K_\text{p}=50$).}
\label{fig:ccdf}
\end{figure}

\begin{table}[!t]
\centering
\caption{PAPR, PA Operating Point, Peak-Power-Limited BER Gain, and Complexity per Symbol ($\text{CCDF}=10^{-3}$)}
\label{tab:summary}
\footnotesize
\setlength{\tabcolsep}{2.6pt}
\begin{tabular}{l c c c c c c}
\hline
\textbf{Method} & \textbf{PAPR} & \textbf{$\eta_\text{A}$} & \textbf{$\eta_\text{B}$} & \textbf{BER gain} & \textbf{Real} & \textbf{Side}\\
 & \textbf{[dB]} & & & \textbf{[dB]} & \textbf{mult.} & \textbf{info.}\\
\hline
Conventional & $11.85$ & $3.3\%$ & $20.1\%$ & -- & -- & -- \\
\ac{PTS} ($D=4$) & $9.06$ & $6.2\%$ & $27.7\%$ & $2.80$ & $0.92$~M & 6 bits \\
\ac{TR} & $9.75$ & $5.3\%$ & $25.6\%$ & $1.97$ & $3.41$~M & -- \\
\ac{DQN} (all) & $9.35$ & $5.8\%$ & $26.8\%$ & $2.26$ & $56.1$~M & -- \\
\ac{DQN} ($L=64$) & $9.35$ & $5.8\%$ & $26.8\%$ & $2.26$ & $5.64$~M & -- \\
\ac{TR}+\ac{DQN} ($L=64$) & $\mathbf{9.02}$ & $\mathbf{6.3\%}$ & $\mathbf{27.8\%}$ & $2.57$ & $8.95$~M & -- \\
\hline
\end{tabular}
\end{table}

\subsection{PAPR Performance}
Fig.~\ref{fig:ccdf} and Table~\ref{tab:summary} show that conventional \ac{OFDM} reaches $11.85$~dB at $\text{CCDF}=10^{-3}$, and that the distributions of the methods have clearly different shapes. \ac{PTS} transmits the best of $64$ correlated candidates, so its \ac{CCDF} is the steepest: it is the worst method for $\text{CCDF}>10^{-2}$ but reaches $9.06$~dB at $10^{-3}$. \ac{TR} reduces many peaks per iteration and is the best stand-alone method for $\text{CCDF}\gtrsim3\times10^{-2}$, but has the heaviest tail ($9.75$~dB), because the quantization of its gradient-like update to $16$-\ac{QAM} discards part of the correction, mainly in the symbols with the largest peaks. The \ac{DQN}, whose reward is the exact \ac{PAPR} variation and whose actions lie in $\mathcal{Q}$, concentrates its $16$ decisions on the largest peaks and outperforms \ac{TR} by $0.4$~dB in the tail, at both $10^{-3}$ ($9.35$~dB) and $10^{-4}$.

\ac{TR}+\ac{DQN} combines both mechanisms: \ac{TR} coarsely reduces all peaks and the \ac{DQN} removes the residual peaks caused by quantization. It achieves the lowest \ac{PAPR} over the whole \ac{CCDF}, $0.73$~dB and $0.33$~dB below \ac{TR} and \ac{DQN} at $10^{-3}$; it is slightly better than \ac{PTS} at this level ($9.02$ versus $9.06$~dB), about $1$~dB better in the body of the distribution, and practically coincident at $10^{-4}$ ($\approx9.4$~dB), with no side information or candidate search. Since the policy was trained only with random initial pilots, this gain shows that it learned a general peak-cancellation rule.

\subsection{BER and Power Amplifier Operating Point}
\begin{figure}[!t]
\centering
\includegraphics[width=0.88\columnwidth]{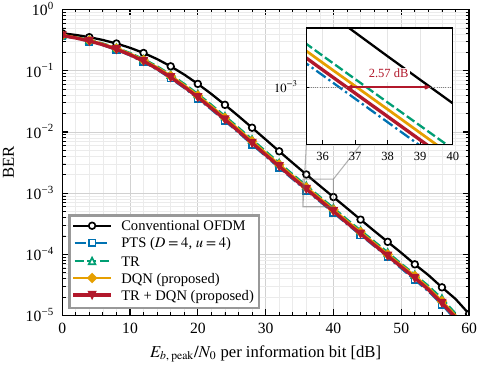}
\caption{\ac{BER} per information bit over the flat Rayleigh channel for the same peak power $P_\text{max}$, with the back-off of each method dimensioned at $\text{CCDF}=10^{-3}$ and an ideal soft limiter.}
\label{fig:ber_peak}
\end{figure}

\begin{figure}[!t]
\centering
\includegraphics[width=0.78\columnwidth]{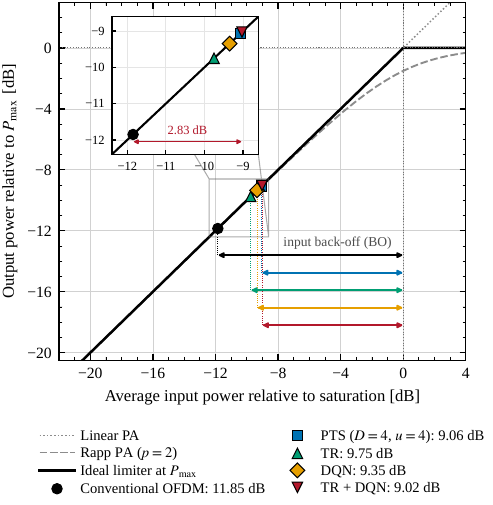}
\caption{Average operating point of each method on the AM/AM characteristic of the \ac{PA}, with the back-off (BO) dimensioned at $\text{CCDF}=10^{-3}$; the inset zooms in on the operating points.}
\label{fig:pa}
\end{figure}

Under the same average power, the \ac{BER} curves of all methods practically overlap: at $\text{BER}=10^{-3}$, conventional \ac{OFDM} and \ac{PTS} require $E_b/N_0=26.09$~dB, and the methods with reserved subcarriers require $26.29$--$26.31$~dB. This $0.2$~dB penalty, $10\log_{10}(1024/974)$, is the whole cost of the pilots and of the spectral efficiency loss, and is the same for \ac{TR}, \ac{DQN}, and \ac{TR}+\ac{DQN}.

The benefit of \ac{PAPR} reduction appears under the peak-power constraint of the \ac{PA}. With the input back-off set to the \ac{PAPR} at $\text{CCDF}=10^{-3}$, $\text{BO}=\text{PAPR}_{10^{-3}}$, the average output power is $\bar{P}_\text{out}=P_\text{max}10^{-\text{BO}/10}$, and the efficiencies of ideal class-A and class-B \acp{PA} are $\eta_\text{A}=\tfrac{1}{2}10^{-\text{BO}/10}$ and \hbox{$\eta_\text{B}=\tfrac{\pi}{4}10^{-\text{BO}/20}$}~\cite{cripps2006rf}. As shown in Fig.~\ref{fig:pa} and Table~\ref{tab:summary}, \ac{TR}+\ac{DQN} moves the operating point $2.83$~dB closer to saturation, so the same \ac{PA} delivers $1.92$ times the average power of conventional \ac{OFDM}, and the class-A and class-B efficiencies increase by $92\%$ and $38\%$, respectively. The \ac{DQN} alone provides $2.50$~dB, $78\%$, and $33\%$, above \ac{TR} ($2.10$~dB, $62\%$, and $27\%$).

Under the same peak power, the \ac{BER} curve of each method is shifted to the right by its back-off. Fig.~\ref{fig:ber_peak} confirms this: at $\text{BER}=10^{-3}$, conventional \ac{OFDM} requires \hbox{$E_{b,\text{peak}}/N_0=39.31$~dB}, whereas \ac{TR}, \ac{DQN}, \ac{TR}+\ac{DQN}, and \ac{PTS} require $37.35$, $37.05$, $36.74$, and $36.51$~dB, i.e., gains of $1.97$, $2.26$, $2.57$, and $2.80$~dB. For the methods with reserved subcarriers, these gains equal their back-off reductions minus the $0.2$~dB pilot penalty. The $0.23$~dB advantage of \ac{PTS} assumes error-free side information.

\subsection{Complexity}
Table~\ref{tab:summary} counts real multiplications per symbol, with a radix-2 \ac{FFT} of size $Kf_a$ as $(Kf_a/2)\log_2(Kf_a)$ complex multiplications. \ac{PTS} is inexpensive for $D=4$, but for $D=8$ it requires $135$~M real multiplications and $14$ bits of side information, and it is the only method that modifies the receiver. With all $800$ update actions, the Q-network dominates the cost of the \ac{DQN}; however, each step is a single dense matrix product with shared parameters, well suited to parallel hardware, whereas the \ac{TR} iterations are sequential \acp{FFT}. With pruning to $L=64$ actions, the cost drops by a factor of $10$, to $5.64$~M, the same order as \ac{TR}; the pruned policy takes the same decision in $83.7\%$ of the $320{,}000$ test steps, and the \ac{PAPR} at $10^{-3}$ is unchanged ($9.35$~dB for \ac{DQN} and $9.02$~dB for \ac{TR}+\ac{DQN}). The Q-network occupies about $52$~kB, training is performed once, offline, and both \ac{TR} and \ac{DQN} have $16$ sequential stages. Measured processing times per symbol on a \ac{GPU} were $71.6$, $49.0$, $168.4$, and $209.7$~$\mu$s for \ac{PTS}, \ac{TR}, \ac{DQN}, and \ac{TR}+\ac{DQN}, respectively.

%=====================================================================
\section{Conclusion}
%=====================================================================
This letter presented a \ac{DQN} that maps reserved subcarriers to points of the data constellation to reduce the \ac{PAPR} of \ac{OFDM}. Single-pilot actions, peak-based features, and a shared Q-network make it scale to $801$ actions with fixed latency, and pruning brings its cost to the order of \ac{TR}. The \ac{DQN} reduces the \ac{PAPR} by $2.50$~dB at $10^{-3}$, outperforming \ac{TR} in the tail that sets the \ac{PA} back-off, and the hybrid \ac{TR}+\ac{DQN} reaches $2.83$~dB, matching \ac{PTS} without side information or additional training. Under a peak-power constraint, this yields $1.92$ times more average power, class-A and class-B efficiency gains of $92\%$ and $38\%$, and a $2.57$~dB \ac{BER} gain, at a cost of only $0.2$~dB under an average-power constraint. Future work will investigate continuous-action \ac{RL} algorithms to overcome the quantization of the pilot values.

\bibliographystyle{IEEEtran}
\bibliography{References}

\end{document}